\documentclass[runningheads]{llncs}

\usepackage[T1]{fontenc}
\usepackage{newtxtext}
\usepackage[varvw]{newtxmath}
\usepackage{graphicx}
\usepackage{booktabs}
\usepackage{amsmath}
\usepackage[ruled,vlined]{algorithm2e}
\usepackage{xcolor}
\usepackage{placeins}
\usepackage{makecell}
\usepackage{multirow}
\usepackage{tabularx}
\usepackage{wrapfig}
\usepackage{subcaption}
\usepackage[numbers,sort&compress]{natbib}
\newcommand{\e}{\mathrm{e}}
\newcommand{\E}{\mathbb{E}}
\newcommand{\Real}{\operatorname{Re}}
\newcommand{\clip}{\operatorname{clip}}
\newcommand{\method}{Streak2Inverse}

\newcommand{\SW}{SW} 

\begin{document}

\title{\method: Measurement-Consistent Zero-Shot Denoising for Dark-Field Computed Tomography}
\titlerunning{\method}

\author{
    Ahmed~Kallala\textsuperscript{$\ast$$\dagger$1,2} \and
    Daniel~Frey\textsuperscript{$\ast$1,2} \and
    Theresa~Hiu\textsuperscript{1,2} \and
    Johannes~B.~Thalhammer\textsuperscript{1,2,3,4} \and
    Tina~Dorosti\textsuperscript{1,2,3} \and
    Zijin~Huang\textsuperscript{1,2} \and
    Sofia~Demianova\textsuperscript{1,2} \and
    Hongyi~Gao\textsuperscript{1,2} \and
    Julian~McGinnis\textsuperscript{5,6} \and
    Franz~Pfeiffer\textsuperscript{1,2,3,4} \and
    Daniel~Rueckert\textsuperscript{5,6,7} \and
    Florian~Schaff\textsuperscript{1,2}
}
\authorrunning{A. Kallala and D. Frey et al.}
\institute{
    Chair of Biomedical Physics, Department of Physics, TUM School of Natural Sciences, Technical University of Munich (TUM), Garching, Germany \and
    Munich Institute of Biomedical Engineering, TUM, Garching, Germany \and
    Institute for Diagnostic and Interventional Radiography, School of Medicine and Health, TUM University Hospital, TUM, Munich, Germany \and
    TUM Institute for Advanced Study, TUM, Garching, Germany \and
    Chair of AI in Healthcare and Medicine, Institute for AI and Informatics in Medicine, TUM University Hospital, TUM, Munich, Germany \and
    Munich Center for Machine Learning (MCML), TUM, Munich, Germany \and
    Department of Computing, Imperial College London, London, United Kingdom
    }
\begingroup
\renewcommand{\thefootnote}{}
\footnotetext{
    \textsuperscript{$\ast$} Equal contribution\\
    \textsuperscript{$\dagger$} Corresponding author (\email{ahmed.kallala@tum.de})
}
\endgroup

\maketitle

\begin{abstract}
With the development of the first human-scale dark-field computed tomography (DFCT) prototype, clinical translation of functional pulmonary imaging based on small-angle X-ray scattering has become increasingly feasible. 
However, incomplete sampling in the continuously rotating Talbot--Lau interferometer causes pronounced streak artifacts in reconstructions.  
We propose \method, a zero-shot per-scan dark-field signal enhancement framework that extends the Noise2Inverse principle to the measured interferogram domain, enabling artifact suppression without population-level training. 
By introducing a complex phasor representation, we separately address uncorrelated noise and systematic bias through a two-stage refinement strategy. 
Interleaved subsets provide input-target pairs for attenuation-guided self-supervised denoising, followed by a phase-updated refinement step to correct Rician bias while explicitly promoting measurement consistency. 
We evaluate our method on simulated data, achieving a mean improvement of about +7\,dB in peak signal-to-noise ratio over standard sliding-window processing, with structural similarity increasing by more than 50\%. 
Furthermore, experiments on ex vivo porcine lung scans demonstrate the applicability of our approach for substantially reducing streak artifacts in real DFCT data. 
The consistent performance of fitted models transferred to held-out scans with varying streak patterns highlights the potential of \method \ as a step towards clinical translation of DFCT.

\keywords{
    Computed tomography \and
    Dark-field imaging \and
    Image reconstruction \and
    Inverse problems \and
    Self-supervised learning \and 
    Streak reduction
}
\end{abstract}

\section{Introduction}

Dark-field computed tomography (DFCT) generates image contrast from small-angle X-ray scattering, which is sensitive to microstructure below the detector resolution~\cite{pfeifferPhase2006,pfeiffer2008hard}. 
Whereas conventional imaging records only attenuation, a Talbot--Lau grating interferometer simultaneously provides three complementary contrasts: attenuation (ATT), differential phase (dP), arising from refraction, and scattering-based dark-field (DF). The latter has shown clear potential for the detection of lung alterations in animal models, such as emphysema, fibrosis, pneumothorax, and cancer~\cite{hellbachVivo2015,yaroshenkoImproved2015,hellbachFacilitated2016,schererXray2017}. 
Clinical studies have confirmed the diagnostic value of DF chest radiography, motivating its extension to three-dimensional quantitative imaging~\cite{willerXray2021,frank2021dosimetry,gassertXray2021,urbanQualitative2022,gassert2022dark,urbanDarkField2023a,dorostiEstimating2025}. 
Recently, a human-scale prototype scanner has been realized by integrating gratings into a commercial clinical computed tomography (CT) gantry~\cite{viermetz2022dark}. 
However, this scanner lacks a mechanism for controlled grating displacement, precluding the direct application of conventional phase-stepping techniques to compute the DF signal. 
Instead, phase retrieval relies on exploiting system-induced vibrations, with advanced signal processing requiring analytical vibrational models and signal demodulation algorithms~\cite{schmidModeling2023,haeuseleRobust2024}.

Sliding-window (\SW{}) phase retrieval treats adjacent shots as a stack of stepped interferograms and enables recovery of phase information in continuous-acquisition setups~\cite{haeuseleAdvanced2023}. 
However, streak artifacts caused by crosstalk between image channels remain a major challenge to the clinical translation of DFCT. 
These artifacts stem from gantry motion within each window, violating the assumption of time-constant parameters in the signal model, in particular when attenuation changes rapidly across shots near pointed structures. %
Convolutional neural networks (CNNs), particularly U-Net architectures~\cite{ronnebergerUNet2015}, have shown promise for sparse-view and dark-field CT streak reduction~\cite{riesImproving2024,kumschierStreak2024}. 
However, supervised approaches are inherently constrained by limited training data and domain shifts in prototype systems.  
Crucially, an artifact-free ground truth (GT) remains unavailable, as even multi-rotation reconstructions acquired at substantially higher dose retain residual streaks. 

Noise2Inverse (N2I) is commonly used as a self-supervised denoising method for tomography that requires no data beyond the noisy acquisition itself~\cite{hendriksenNoise2Inverse2020a}.
By training a network to map between reconstructions of disjoint subsets with statistically independent noise, N2I converges to the expected clean reconstruction. 
Its justification, however, relies on a linear reconstruction operator; for non-linear reconstructions, the network may average and retain bias introduced by the non-linearity \cite{hendriksenNoise2Inverse2020a}. 
Continuous-acquisition DFCT is such a case: signal distortions enter at the interferogram level, and the non-linear \SW{} retrieval maps them into streak artifacts and a systematic amplitude bias. 

This systematic bias is thus shared by all sinogram-domain splits and cannot be removed directly. 
Moreover, N2I imposes no measurement-consistency constraint on its prediction, which renders it ill-suited for our problem. 

To address these challenges, we propose \method, a zero-shot, self-supervised framework for enhancing continuously acquired grating-based DFCT reconstructions. 
We split measured interferograms before \SW{} phase retrieval and eliminate orthogonal noise components using a complex phasor representation, which additionally offers an intuitive geometric interpretation of the underlying process. 
In summary, this work includes the following contributions:
\begin{itemize}
    \item A scan-specific attenuation-guided dark-field signal enhancement network that eliminates reliance on training data.
    \item A measurement-consistent refinement step leveraging differential phase information to correct Rician bias and residual errors surviving the first denoising network.
    \item A systematic evaluation based on simulated and real-world data, ablation studies, and robustness analyses as reliability assessment. 
\end{itemize}

\section{Method}

\begin{figure}[tb!]
  \centering
  \includegraphics[width=\linewidth]{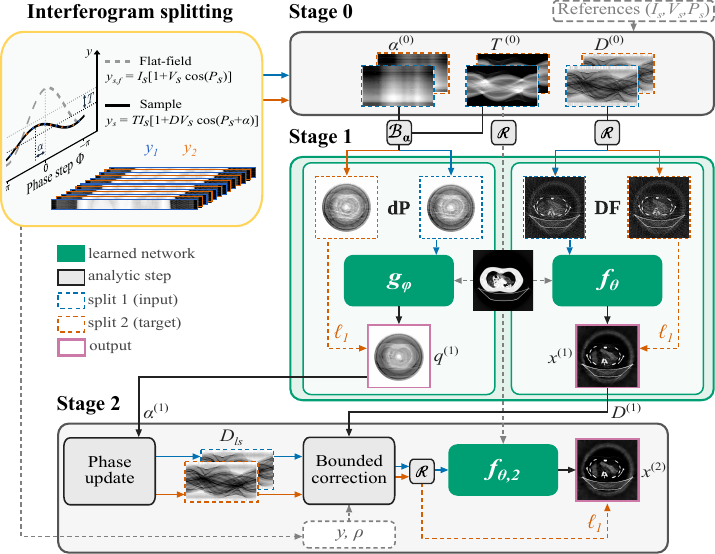}
  \caption{Zero-shot dark-field signal enhancement with \method. Self-supervised attenuation-guided networks $f_\theta$ and $g_\varphi$ remove uncorrelated noise and artifacts in the dark-field $x^{(1)}$ and differential phase $q^{(1)}$ channel, respectively. The latter is used to update phase information and reduce initial bias. A final network $f_{\theta,2}$ removes residual noise to obtain the enhanced reconstruction $x^{(2)}$. 
  }
  \label{fig:pipeline}
\end{figure}

An overview of our method is illustrated in Fig.~\ref{fig:pipeline}. 
We deconstruct the streak artifact removal problem into several stages: 
\textbf{Stage 0} splits a stack of measured interferograms into two subsets and reconstructs them independently into paired axial input and target slices using the standard \SW{} algorithm. 
\textbf{Stage 1} trains self-supervised denoisers on these paired slices for both dP and DF, converging to the underlying signal and removing zero-mean noise. \textbf{Stage 2} refines the DF amplitude under a measurement-consistency constraint using the improved dP estimate. 

\subsection{Sliding-window Phase Retrieval (Stage 0)}
\label{subsec:stage0}

\paragraph{Signal Formation.}
Talbot--Lau interferometry utilizes three gratings generating interference patterns in the X-ray beam path. 
In phase-stepping, the same object is scanned at different grating positions, resulting in sinusoidal intensity variations at each detector pixel. These variations are compared with those from a reference scan without the sample to obtain the final images~\cite{pfeifferPhase2006}.
For a phase step $s$, the interferogram $y_s$ (also called fringe pattern or shot) truncated to the first-order Fourier series is given by: 
\begin{equation}
     y_s = T I_s \left( 1 + V_s D \cos(P_s + \alpha) \right),
     \label{eq:retrieval}
\end{equation}
where $I_s$, $V_s$, and $P_s$ denote the mean intensity, visibility, and phase retrieved from the flat-field reference scan.  
$T$, $D$, and $\alpha$ refer to the sample-induced transmission, the relative visibility reduction, and the fringe pattern shift. 
We distinguish between measured per-shot values, denoted by subscript $s$, and the latent, noise-free GT.
Typically, grating-based CT is realized as a step-and-shoot approach with a full stepping series at each angular position. 
In our continuous-acquisition system, gantry rotation and grating movement happen simultaneously, which requires advanced phase retrieval approaches. 

\paragraph{Signal Demodulation.}
Our standard method for retrieval of the aforementioned quantities for a single-rotation scan at clinically acceptable dose levels follows a two-pass \SW{} procedure~\cite{haeuseleAdvanced2023}. 
In the first pass, the transmission $T$ is estimated per pixel from $y_s$. 
In the second pass, the measurements are normalized by this value. 
With the angle sum trigonometric identity, we get from \eqref{eq:retrieval}:
\begin{equation}
    z_s = \rho I_s + D\cos(\alpha) \,I_sV_s\cos(P_s) 
    - D\sin(\alpha) \,I_sV_s\sin(P_s) + \varepsilon_s.
    \label{eq:normalized_signal}
\end{equation}
Here, we introduce $\rho$ as a nuisance offset and $\varepsilon_s$ as measurement noise.
A weighted least-squares with shot weights $w_s$ over a local window of 13 adjacent shots (covering the full extent of accessible grating period displacement) estimates the tuple $(\rho,\kappa_c,\kappa_s)$ with $\kappa_c=D\cos\alpha$ and $\kappa_s=-D\sin\alpha$, from which $D$ and $\alpha$ are extracted. 
By sliding the window to the neighboring shot, the estimation is repeated, eventually resulting in complete sinograms. 
For ATT and DF, the Feldkamp-Davis-Kress (FDK) operator $\mathcal{R}$ is applied to $T$ and $D$, respectively, yielding 2D axial slices. 
In contrast, dP is obtained by applying a specific operator $\mathcal{B}_\alpha(\alpha, T)$, which uses $T$ to subtract dynamic air-offsets prior to a Hilbert filter and 2D back-projection. 

\subsection{Phasor Noise Model}
\label{subsec:phasor}

\begin{figure}[tb!]
    \centering
    \includegraphics[width=.8\linewidth]{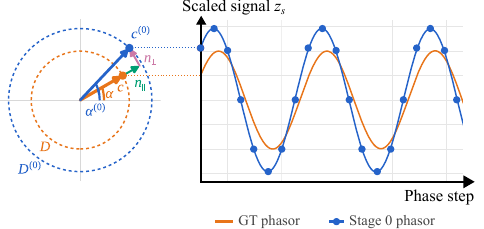}
    \caption{
    Complex phasor representation of the dark-field (DF) signal, with magnitude $D^{(0)}=|c^{(0)}|$ and phase shift $\alpha^{(0)}=\arg c^{(0)}$. 
    Noise contributions $n_\parallel$ and $n_\perp$ are successively removed through self-supervised denoising (Stage 1) followed by phase projection and repeated zero-mean denoising (Stage 2).
    }
    \label{fig:phasor}
\end{figure}

For the mathematical formulation of our proposed method, it is advantageous to combine retrieved quantities into a single complex phasor:
\begin{equation}
    c^{(0)} = \kappa_c - i\kappa_s = D^{(0)}\e^{i\alpha^{(0)}}, \quad D^{(0)}=|c^{(0)}|, \quad \alpha^{(0)}=\arg c^{(0)}.
    \label{eq:phasor}
\end{equation}
The superscript $(0)$ indicates the \SW{} retrieved variable (Stage 0). 
We provide an intuitive depiction of the phasor concept in Fig.~\ref{fig:phasor}.

\paragraph{Noise Decomposition.}
While split-based denoising exploits the independence of noise between measurement subsets, it cannot eliminate systematic errors shared between their reconstructions.
The complex phasor representation provides insight into this limitation by distinguishing parallel and perpendicular noise contributions relative to the underlying signal. Following~\cite{chabior2011snr}, we consider photon statistics only, approximated as a Gaussian distribution due to high photon counts $N$. As a linear least-squares estimate from the shots, the phasor inherits this Gaussianity. 
The decomposition reads
\begin{equation}
     c^{(0)}=(D+n_\parallel+i n_\perp)\e^{i\alpha},\quad n_\parallel,n_\perp\stackrel{\mathrm{approx.}}{\sim}\mathcal N(0,\sigma^2), \quad \sigma^2 \propto 1/(N T V_s^2).
     \label{eq:noise}
\end{equation}
Here, $n_\parallel$ and $n_\perp$ have equal variance for balanced phase sampling.

\paragraph{Rician Bias.}
Because $D^{(0)} = |c^{(0)}|$ is retrieved as a magnitude, the out-of-phase noise $n_\perp$ increases its value: $D^{(0)}$ follows thus a Rician distribution with mean 
\begin{equation}
     \E[D^{(0)}] = \sigma\sqrt{\tfrac{\pi}{2}}\;L_{1/2}\!\left(-\tfrac{D^2}{2\sigma^2}\right)
     \;\approx\; D+\frac{\sigma^2}{2D}\quad (D\gg\sigma),
     \label{eq:rice-mean}
\end{equation}
where $L_{1/2}$ is the Laguerre polynomial of order 1/2~\cite{chabior2011snr}. 
For $D\to 0$, the mean saturates at $\sigma\sqrt{\pi/2}\approx 1.25\,\sigma>  0$. 
From~\eqref{eq:noise}, this floor scales as $1/\sqrt{T}$, i.e., low DF signal reflects ATT rather than scattering, which is why the bias concentrates behind highly attenuating structures. 
In line integrals, it manifests as missing projection density: 
\begin{equation}
     \mathbb{E}[-\ln D^{(0)}] = -\ln D - \frac{1}{2} E_1\!\left(\frac{D^2}{2\sigma^2}\right).
     \label{eq:rician-ln-bias}
\end{equation}
Here $E_1$ is the standard exponential integral. The line integral bias is therefore more visible for $D\lesssim 2\sigma$, i.e., in photon-starved (low $T$) rays, and negligible elsewhere. 
Being a deterministic function of $D$ and $\sigma$, this bias is shared by all subsets and survives Stage 1, remaining in $D^{(1)}$. 
Back-projection maps this error into long streaks along the corresponding projection directions of photon-starved paths at sharp boundaries.
Therefore, a second denoising stage is introduced to minimize this bias and enforce consistency with the experimental measurements. 
The phase $\alpha^{(0)}=\arg c^{(0)}$ is unbiased under our noise model and needs no refinement.

\subsection{Self-supervised Denoising (Stage 1)}
\label{subsec:stage1}
Whereas N2I creates input-target pairs in the sinogram domain, we instead split the raw interferograms prior to retrieval (Stage 0), which diminishes the correlation between streak artifacts of the resulting sub-reconstructions. We partition the measured shots into $K=2$ interleaved subsets, assigning shot $s$ to subset $k$ if $s \equiv k+1 \pmod{K}$. 
This yields input-target pairs with independent Poisson noise. Rician bias remains shared between these sets, but parallel phasor noise can be reduced using the self-supervised networks. 
For the DF channel, we apply clipping to keep the logarithm defined %
and compute the line integrals $p^{(0)}_k=-\ln(D^{(0)}_k)$, followed by the reconstruction $x_k^{(0)}=\mathcal R[p_k^{(0)}]$. 
For the differential-phase channel, the initial image is reconstructed as $q_k^{(0)}=\mathcal B_\alpha\!(\alpha_k^{(0)}, T)$. 

\paragraph{Zero-Shot Denoising.} 
Stage 1 denoises both contrasts independently with two separate networks, $f_\theta$ for DF and $g_\phi$ for dP, which receive their respective subset reconstructions together with the attenuation $a_k = \mathcal R[-\ln T_k^{(0)}]$ as input. 
Analogously, for the enhanced DF image $x_k^{(1)}=f_\theta(x_k^{(0)},a_k)$, the network predicts the held-out subset by minimizing the mean absolute error ($\ell_1$-loss)
\begin{equation}
    \mathcal{L}(\theta) = \tfrac{1}{2}\Big[
    \ell_1\big(f_\theta(x_1^{(0)},a_1),\,x_2^{(0)}\big) +
    \ell_1\big(f_\theta(x_2^{(0)},a_2),\,x_1^{(0)}\big)\Big]
     \label{eq:df-s2i}
\end{equation}
Consequently, this formulation requires neither pre-training nor dedicated domain-true training data. 
Using the forward projector $\mathcal A$, we obtain the projected amplitude $D_k^{(1)}=\exp[- \mathcal A x_k^{(1)}]$. 
For the enhanced phase $ q_k^{(1)}=g_\phi( q_k^{(0)},a_k)$, the loss is computed as
\begin{equation}
    \mathcal{L}(\phi) = \tfrac{1}{2}\Big[
    \ell_1\big(g_\phi( q_1^{(0)},a_1),\, q_2^{(0)}\big) +
    \ell_1\big(g_\phi( q_2^{(0)},a_2),\, q_1^{(0)}\big)\Big]
     \label{eq:dp-s2i}
\end{equation}
The final image is obtained by mapping the frequency-space derivative of the residual back to the retrieved phase:
\begin{equation}
     \alpha_k^{(1)}=\alpha_k^{(0)}+
     c_{\alpha,k}\,\partial_u\mathcal A
     \!\left(q_k^{(1)}-q_k^{(0)}\right),
     \label{eq:alpha-update}
\end{equation}
where $c_{\alpha,k}$ recalibrates the units to the measurement space via least-squares fitting against the raw phase and  $\partial_u \mathcal A = \mathcal{F}^{-1}[ 2\pi i \xi \cdot \mathcal{F}[\mathcal A]]$. 
Here, $\mathcal{F}$ denotes the Fourier transform and $\xi$ the frequency variable. 
In contrast to directly using $q_k^{(1)}$, this model preserves systematic hardware phase baselines, which would otherwise propagate into azimuthal artifacts. %

\paragraph{Attenuation-guided Network.} 
All image domain predictors use the same dual-input Multiscale Dense (MSD) CNN \cite{doi:10.1073/pnas.1715832114}. 
We cross-inform this network with the attenuation contrast as anatomical regularization. 
The primary input ($x_k^{(0)}$ or $q_k^{(0)}$) is processed by a shallow encoder (32 channels), then  by six densely connected layers with growth rate 8 and dilations  $d \in \{1, 2, 4, 8, 16, 1\}$. These capture streaks across different scales while preserving fine-level features. 
With approximately 102k parameters, compared to millions for typical denoising networks, the design makes per-scan fitting fast and computationally feasible.
The secondary input $a_k$ goes through a separate encoder (also 32 channels), whose extracted features modulate the MSD core via spatially adaptive normalization (SPADE) \cite{park2019semanticimagesynthesisspatiallyadaptive}. 
Because \SW{} retrieval yields an ATT reconstruction with a much higher signal-to-noise ratio than DF and dP, we use it as a structural regularizer against over-smoothing, a typical problem of self-supervised networks. Its sharp edges inform the network about boundaries that are ambiguous in the noisy DF and dP images. 

\subsection{Measurement-consistent Refinement (Stage 2)}
\label{sec:stage2}
Although Stage 1 training effectively removes the stochastic noise and artifacts specific to each subset in DF scans, it encounters two main limitations---removing errors shared between subsets, and ensuring consistency with the initial measurements. 

\paragraph{Phase Update.}
We incorporate acquisition physics to refine Stage 1 predictions. 
Keeping $T^{(0)}$ and $\rho^{(0)}$ from Stage 0 and replacing $\alpha^{(0)}$ by the denoised $\alpha^{(1)}$ of Eq.~\eqref{eq:alpha-update}, we re-estimate the DF value (subset index $k$ suppressed). The fit is linear in $D$, and for balanced phase sampling, its closed-form solution reduces to projecting the \SW{} retrieved phasor onto the updated phase direction:
\begin{equation}
    \begin{split}
     D_{ls}(z_s;\alpha^{(1)})
     &=\underset{ D\in\mathbb R}{\arg\min}\, 
     \sum_s w_s\!\left[
     z_s- \left( \rho I_s+ D\,h_s(\alpha^{(1)}) \right)
     \right]^2 \\ 
     &= \Real\!\left(c^{(0)}\e^{-i\alpha^{(1)}}\right)=(D+n_\parallel)\cos\delta+n_\perp\sin\delta, 
    \end{split}
     \label{eq:locked}
\end{equation}
where $h_s(\alpha^{(1)}) = I_sV_s\cos(P_s+\alpha^{(1)})$ is the wave term, and \(\delta=\alpha^{(1)}-\alpha\) refers to the residual phase error. 
For an exact phase $\delta=0$, the quadrature component causing the Rician noise disappears and $D_{ls}=D+n_\parallel$. 
For small phase errors, the quadrature noise leaks in as $n_\perp\sin\delta$, which has zero mean provided $\delta$ is independent of the raw phasor noise. 
Under the same assumption, the amplitude is only attenuated in second order: $\E [ D_{ls} ] = D\cos\delta\approx D(1-\delta^2/2)$. 

Although $D_{ls}$ restores the missing low-$D$ line integrals, it is not a physically plausible amplitude. 
Its in-phase noise is Gaussian-symmetric, so for $D=\sigma$, it is negative with probability $\approx16\%$. 
Clipping at zero before applying the negative logarithm reintroduces a positive bias at exactly these lines, since $\E[\max(0, D_{ls})]>\E [D_{ls}]$. 
Accordingly, we use $D_{ls}$ only as a signed discrepancy with respect to the strictly positive Stage 1 result $D^{(1)}$. 
This is why Stage 1 cannot be skipped: using $D_{ls}$ as the amplitude anchor would turn its own noise into a shared line-integral bias of order $\sigma^2/2D^2$ after the logarithm (we refer to this as raw anchor in the ablation study).

\paragraph{Bounded Correction.}
The error $\Delta$ is evaluated in the measurement domain, as the difference between the measured and forward-predicted shots,
\begin{equation}
      z_s^{(1)}=\mathcal M(D^{(1)},\alpha^{(1)},\rho^{(0)}), \quad \Delta = \frac{\sum_s w_s h_s(\alpha^{(1)})[z_s-z_s^{(1)}]}
      {\sum_s w_s h_s^2(\alpha^{(1)})} = D_{ls}-\langle D^{(1)}\rangle.
 \label{eq:correction}
\end{equation}
Here, $\mathcal M$ refers to the forward model described in~\eqref{eq:normalized_signal}, $\rho^{(0)}$ fixed, and $\langle D^{(1)}\rangle$ is the $w_s h_s^2$-weighted window average. 
$\Delta$ is thus a data consistency term: it is negative, where $D^{(1)}$ is inflated by the Rician floor, and it vanishes when Stage 1 prediction explains the measured shots along the denoised phase. The window-average avoids penalizing sharp Stage 1 predictions for the \SW{} blur.
We bound the correction by robust standard deviation $\hat\sigma_\Delta = 1.4826 \ \mathrm{MAD}(\Delta)$ estimated per detector row:
\begin{equation}
 \tilde D=\max\!\big(\epsilon,\ D^{(1)}+\clip(\Delta,-\hat\sigma_\Delta,\hat\sigma_\Delta)\big), \quad \epsilon=10^{-8},
 \label{eq:bound}
\end{equation}
a floor that was never reached in our data. 
Because the median absolute deviation ($\mathrm{MAD}$) is robust to sparse large deviations, $\hat\sigma_\Delta$ mainly reflects the in-phase noise, and the bias correction is low enough to pass the bound, while noise outliers are rejected. 

\paragraph{Residual Denoising.}
Since each subset is corrected with its own original measurements, the line integrals $\tilde p_k=- \ln(\tilde D_k)$ remain approximately independent across subsets. 
Their reconstructions $\tilde x_k = \mathcal{R}[\tilde p_k]$ train a second \method \ network from scratch as in Section~\ref{subsec:stage1}. 
This removes residual zero-mean in-phase noise:
\begin{equation}
    x^{(2)}=\frac{1}{2}\sum_{k=1}^{2}x_k^{(2)}
    =
    \frac{1}{2} \big(f_{\theta,2}(\tilde{x}_1,a_1)+f_{\theta,2}(\tilde{x}_2,a_2) \big).
    \label{eq:final}
\end{equation}

\paragraph{Implementation.}
Each network ($f_\theta$, $g_\phi$ and $f_{\theta,2}$) was fitted once per scan with Adaptive Moment Estimation Adam (learning rate $3\cdot10^{-4}$, batch size 2, 600 steps) on random $512\times512$ crops from the slices of all detector rows. 
We found that using two subsets ($K=2$) provided the best balance between computational efficiency and denoising performance. 
The full pipeline, including retrieval and reconstruction, took at most 100 seconds on an NVIDIA RTX A4000 (16 GB). 

\subsection{Datasets and Evaluation}

\paragraph{Simulated Data.}
A simulation study was conducted using a modified numerical FORBILD thorax phantom providing ATT, DF, and dP channels, which we forward-projected with the geometry of the prototype scanner~\cite{yu2012simulation,haeuseleAdvanced2023}. 
Each simulation comprised 2400 shots over a single continuous gantry rotation, yielding 32 axial slices per reconstructed volume.  
For each shot, $I_s$, $V_s$, and $P_s$ were obtained from a reference air scan. 
As a result, the simulation incorporates the system-specific phase vibration trajectory. 
Fringe intensities were generated following \eqref{eq:retrieval} and then Poisson-sampled using $N=1\cdot 10^8$
total incident photons per detector pixel matching experimental data~\cite{haeuseleAdvanced2023}. 
\SW{} phase retrieval (Stage 0), Stage 1, and Stage~2 processing were then applied successively. 

\paragraph{Experimental Data.}
We acquired axial single-rotation scans of an anthropomorphic phantom (Lungman N1, Kyoto Kagaku, Tokyo, Japan) containing ex vivo porcine lungs ventilated through the trachea. 
Measurements were performed using a prototype DFCT system (Brilliance iCT, Philips Healthcare) at 80\,kVp, 550\,mA, and a rotation time of 1.5\,s, amounting to twenty scans with 2400 shots each at varying phantom positions. 
In the absence of true GT data, we evaluated performance against multi-rotation (MultiRot) reconstructions recorded at 10-fold radiation dose. 

\paragraph{Quantitative Evaluation.}
Performance was quantified using peak signal-to-noise ratio (PSNR) and structural similarity index measure (SSIM). 
Whereas the simulated data provided a numerical GT for reference, experimentally acquired MultiRot reconstructions retained residual artifacts. 
Therefore, we further extended the evaluation by considering filtered reference variants: MultiRot processed with a wavelet-based denoising filter (MultiRot+Wavelet), and MultiRot denoised using a conventional population-level N2I model (MultiRot+N2I). 
The latter provides a suitable choice for reference enhancement, as multi-rotation acquisitions allow consecutive rotations to be treated as phase-stepping~\cite{haeuseleAdvanced2023}, yielding largely independent projection subsets that approximately meet the assumptions of the original N2I formulation~\cite{hendriksenNoise2Inverse2020a}. 
In contrast, direct application of N2I to single-rotation data is infeasible because of strongly correlated noise and streaks, as each projection is retrieved from partially overlapping 13-shot windows. 

\section{Results and Discussion}

\subsection{Simulated Data}
\label{sec:simulation}

\paragraph{Performance Evaluation.}

\begin{figure}[t!]
  \centering
  \includegraphics[width=\textwidth]{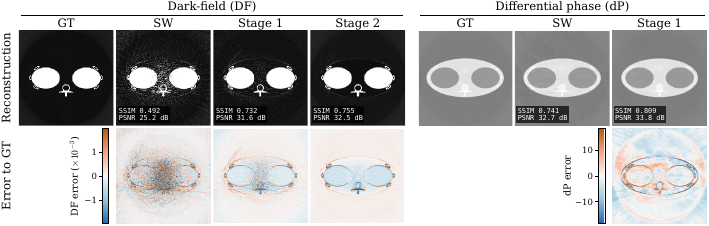}
  \caption{
    Enhancement of simulated FORBILD thorax phantom data. DF and dP reconstructions (top) with their ground-truth (GT) errors (bottom). Stage 1 removes bulk artifacts remaining after sliding-window (SW) processing. Stage 2 reduces residual artifacts in DF through the phase-informed bias correction.
    }
  \label{fig:simulated_results_v2}
\end{figure}

The self-consistency of the resulting reconstructions was quantified using PSNR and SSIM with respect to the numerical ground truth. 
The results are presented in Tab.~\ref{tab:multiseed} and exemplified in Fig.~\ref{fig:simulated_results_v2}. 
Stage 1 reduces most of the streak artifacts associated with \SW{} for both contrasts. 
For the DF channel, Stage 2 further decreases residual errors, especially near the central bone region where magnitude-based phasor denoising typically introduces a low-DF bias. 

\begin{table}[b!]
\caption{
    \method \ reconstruction self-consistency across ten independent Poisson realizations for simulated data (32 slices each) under fixed acquisition settings. Mean $\pm$ standard deviation of peak signal-to-noise ratio (PSNR) and structural similarity index measure (SSIM) across all slices and seeds. 
    Best values in bold. 
}
\label{tab:multiseed}
\centering
\makebox[\textwidth][c]{%
\centering
\scriptsize
\begin{tabular*}{\textwidth}{@{\extracolsep{\fill}}lcccc@{}}
\toprule
&
\multicolumn{2}{c}{Dark-field (DF)} &
\multicolumn{2}{c}{Differential phase (dP)} \\
\cmidrule(lr){2-3}
\cmidrule(lr){4-5}
Method & PSNR [dB] $\uparrow$ & SSIM $\uparrow$ & PSNR [dB] $\uparrow$ & SSIM $\uparrow$ \\
\midrule
Stage 0: Sliding-window (SW)
& $25.44 \pm 0.05$
& $0.503 \pm 0.001$
& $32.67 \pm 0.07$
& $0.756 \pm 0.004$ \\
Stage 1: Self-supervised denoising
& $31.30 \pm 0.10$
& $0.751 \pm 0.010$
& $\mathbf{33.52 \pm 0.08}$
& $\mathbf{0.824 \pm 0.009}$ \\
Stage 2: Measurement-consistent refinement
& $\mathbf{32.58 \pm 0.23}$
& $\mathbf{0.774 \pm 0.020}$
& --- & --- \\
\midrule
\SW{} + Noise2Inverse
& $25.62 \pm 0.05$
& $0.528 \pm 0.006$
& $32.97 \pm 0.06$
& $0.792 \pm 0.003$
\\
\SW{} + Block-matching and 3D filtering (BM3D)
& $26.72 \pm 0.08$
& $0.701 \pm 0.002$
& $33.22 \pm 0.06$
& $0.814 \pm 0.003$
\\
\bottomrule
\end{tabular*}
}
\end{table}

\begin{figure}[b!]
    \centering
    \includegraphics[width=\textwidth]{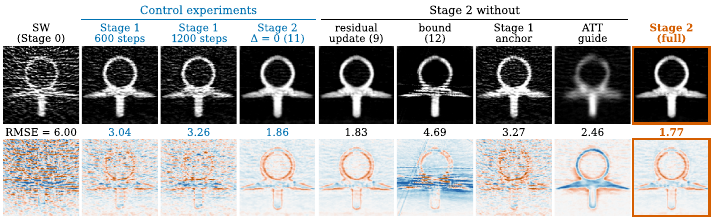}
    \caption{
        Ablation of our method in a bone region-of-interest (ROI) of the simulated phantom. 
        Reconstruction ROIs (top) with root mean square error (RMSE, $\times10^{-3}$) relative to the GT, also shown as signed error maps (bottom).
        Control experiments: Stage 1 for 600 steps (default); Stage 1 for 1200 steps; cascade denoising without measurement-consistency correction (\ref{eq:correction}), $\Delta=0$. 
        Ablated Stage 2 components: the residual update~\eqref{eq:alpha-update} (denoised phase used directly), the bound~\eqref{eq:bound}, the Stage 1 anchor $D^{(1)}$ (Stage 1 denoising skipped and $D_{ls}$ used), and the ATT guide of all networks. 
        }
    \label{fig:simulated_ablation_roi}
\end{figure}

\paragraph{Ablation Studies.}
\label{sec:ablation}
To isolate the contributions of the individual refinement steps, we perform a systematic ablation of core components. 
We report the root mean square error (RMSE) within each region of interest (ROI), as PSNR and SSIM may be ill-defined on small regions, and present the results in Fig.~\ref{fig:simulated_ablation_roi}. 
First, we rule out additional fitting as the source of the Stage 2 gain: neither training Stage 1 longer for 1200 steps nor fitting a second network (cascade denoising) without a fringe correction ($\Delta=0$) reaches Stage 2 performance (single-seed PSNR of 30.9\,dB and 31.5\,dB vs. 32.2\,dB). 
Second, we modify Stage 2 by using the denoised phase directly instead of the residual update~\eqref{eq:alpha-update}, removing outlier bounding~\eqref{eq:bound}, replacing the anchor $D^{(1)}$ with the estimated raw anchor $D_{ls}$ (bypassing Stage 1 DF denoising), and removing the ATT guidance. 
A raw-phase variant is not needed, as it returns $D_{ls}=D^{(0)}$ exactly (see Section~\ref{sec:stage2}). 

\subsection{Experimental Data}
\label{sec:experiments}

\paragraph{Performance Evaluation.}

\begin{table}[b!]
\caption{
    \method \ reconstruction self-consistency across twenty
    experimental lung phantom scans. Mean $\pm$ standard deviation of peak signal-to-noise ratio (PSNR) and structural similarity index measure (SSIM) across all slices.
    Best values in bold.
}
\label{tab:segmentation_metrics}
\centering
\makebox[\textwidth][c]{%
\centering
\scriptsize
\begin{tabular*}{\textwidth}{@{\extracolsep{\fill}}llcccc@{}}
\toprule
& &
\multicolumn{2}{c}{Lungs} &
\multicolumn{2}{c}{Full phantom} \\
\cmidrule(lr){3-4}
\cmidrule(lr){5-6}
Reference & Method & PSNR [dB] $\uparrow$ & SSIM $\uparrow$ & PSNR [dB] $\uparrow$ & SSIM $\uparrow$\\
\midrule
MultiRot
& \SW{}      & $23.85 \pm 0.95$ & $0.327 \pm 0.059$ & $24.03 \pm 0.94$ & $0.268 \pm 0.058$ \\
& Stage 1 & $24.93 \pm 0.88$ & $0.434 \pm 0.081$ & $24.53 \pm 0.48$ & $0.398 \pm 0.079$ \\
& Stage 2 & $\mathbf{25.30 \pm 0.83}$ & $\mathbf{0.459 \pm 0.072}$
          & $\mathbf{24.83 \pm 0.49}$ & $\mathbf{0.429 \pm 0.067}$ \\
\midrule
MultiRot
& \SW{}      & $24.18 \pm 1.03$ & $0.335 \pm 0.062$ & $24.09 \pm 0.93$ & $0.256 \pm 0.059$ \\
+ Wavelet
& Stage 1 & $26.26 \pm 0.89$ & $0.653 \pm 0.087$ & $25.34 \pm 0.47$ & $0.564 \pm 0.085$ \\
& Stage 2 & $\mathbf{26.80 \pm 0.86}$ & $\mathbf{0.709 \pm 0.063}$
          & $\mathbf{25.74 \pm 0.58}$ & $\mathbf{0.633 \pm 0.056}$ \\
\midrule
MultiRot
& \SW{}      & $25.51 \pm 1.48$ & $0.397 \pm 0.090$ & $24.55 \pm 1.26$ & $0.299 \pm 0.082$ \\
+ N2I
& Stage 1 & $33.37 \pm 1.89$ & $0.840 \pm 0.067$ & $33.61 \pm 1.66$ & $0.774 \pm 0.078$ \\
& Stage 2 & $\mathbf{34.48 \pm 1.74}$ & $\mathbf{0.900 \pm 0.029}$
          & $\mathbf{35.69 \pm 1.17}$ & $\mathbf{0.882 \pm 0.027}$ \\
\bottomrule
\end{tabular*}
}
\end{table}

\begin{figure}[b!]
  \centering
  \includegraphics[width=\textwidth]{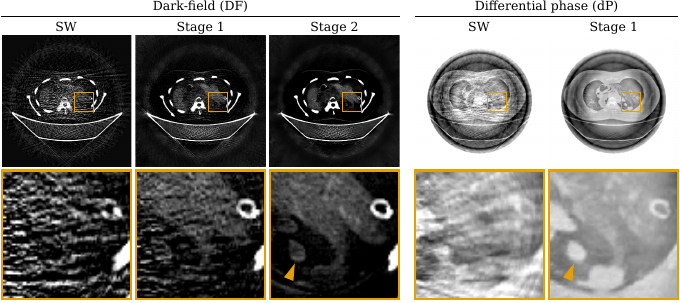}
  \caption{
  Enhancement of a representative experimentally acquired dark-field computed tomography scan. 
  Stage 1 improves upon sliding-window (SW) retrieval, while Stage 2 removes residual DF bias, revealing previously obscured lung structures (arrowhead). 
  }
  \label{fig:multiple_scans}
\end{figure}

\begin{figure}[t!]
  \centering
  \includegraphics[width=\textwidth]{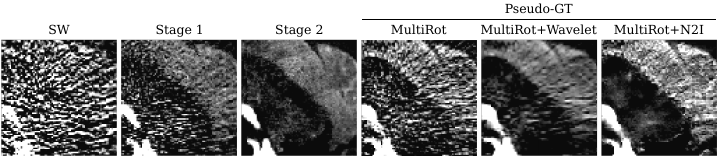}
  \caption{Structural fidelity of enhanced dark-field computed tomography reconstructions compared to multi-rotation (MultiRot) scans. Despite residual streaks in the pseudo-ground-truth (GT), overall correspondence of Stage 2 is visually evident.}
  \label{fig:real_gt}
\end{figure}

Tab.~\ref{tab:segmentation_metrics} reports the PSNR and SSIM against multi-rotation references within the lung and the full phantom, excluding air and the patient table. Stage 2 denoising performs best, but its metric values differ substantially across references, as shown for an example slice in Fig.~\ref{fig:multiple_scans}.
Since the multi-rotation reconstruction incorporates the corresponding single-rotation among its ten rotations, shared streaks remain, which inflate the \SW{} scores. 
As illustrated in Fig.~\ref{fig:real_gt}, this effect is reduced after wavelet filtering and especially after N2I-based denoising, where the gain of Stage 2 over \SW{} is largest. 
Repeating the ablation from Section~\ref{sec:ablation} confirms our main findings, with two exceptions: removing the measurement consistency causes over-smoothing of parenchymal texture, and using the denoised phase directly introduces large-scale distortions.
Stage 1 removes most streaks in both DF and dP. 
Stage 2 further suppresses the residual DF streaks near bone surrogate material. 

\paragraph{Robustness Analysis.}
\label{sec:zero_shot_stability}

\begin{figure}[b!]
    \centering
    \includegraphics[width=\linewidth]{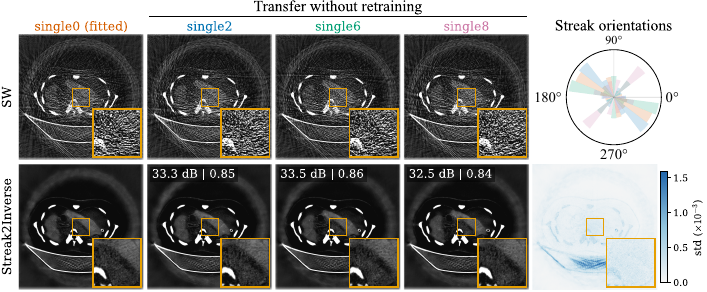}
    \caption{Networks fitted on \texttt{single0} are applied without retraining to further rotations. Top: Sliding-window (SW) inputs and their dominant rotation-specific streak orientations determined with a directional kernel-based ridge detector. Bottom: \method\ results and the standard deviation over the remaining nine rotations as an uncertainty estimate. We report peak signal-to-noise ratio and structural similarity index measure relative to the prediction on \texttt{single0}. 
    }
    \label{fig:rotation}
\end{figure}

We applied networks trained on the first rotation (\texttt{single0}) to nine consecutive rotations of the same object without retraining. 
Because the vibration trajectory differs between acquisitions, so does the spatial distribution of streak artifacts (Fig.~\ref{fig:rotation}). 
The transferred predictions display a quality improvement similar to the prediction on \texttt{single0}, indicating that \method\ is robust to rotation-dependent artifacts while preserving spatially consistent structures, with low variability outside bone and patient table regions.
To further assess generalization, we trained on one half of each scan volume and evaluated on the other, repeating the experiment in both directions across all twenty scans. 
On the held-out half, the predictions agree with those of full-volume fitting at $31.9 \pm 0.4$\,dB and $0.830 \pm 0.020$ SSIM ($32.6 \pm 0.3$\,dB within the lung tissue), at most 1.3\,dB (1.4\,dB within the lung tissue) below the agreement between two full-volume fits differing only in their seed. 
These findings suggest that \method \ generalizes beyond simply memorizing rotation- and slice-specific artifact patterns, even when we subject the model to moderately varied anatomic structures. 

\section{Conclusion}
We presented \method, a self-supervised framework fitted on a per-scan basis that enhances continuous dark-field CT reconstructions without requiring training data. 
Our strategy leverages a two-step approach for phasor denoising. 
By splitting the interferograms before retrieval, Poisson noise becomes independent across subsets, and Stage 1 can remove most prominent sliding-window streaks. 
In Stage 2, the phasor projection turns the Rician bias, which affects all subsets, into zero-mean noise removed by a second network, where we integrate a measurement-consistency step. 
On a simulated thorax phantom, the full pipeline increases the dark-field PSNR by 7.1\,dB over SW, and by 1.3\,dB over Stage 1. 
On real scans, the improvements hold without tuning the hyperparameters, and the denoising pipeline remains stable on held-out slices and unseen streak patterns. 
Since our method is computationally efficient and needs neither training data nor pre-training, it can be directly implemented into continuous-acquisition reconstruction pipelines. 
More broadly, the principle potentially applies to any measurement retrieved as the magnitude of a noisy phasor. 
The next steps include in vivo patient validation together with an unrolled formulation of the phase-amplitude refinement. 

\begin{credits}
\subsubsection{\ackname}
Funding was provided by the European Research Council (ERC Synergy Grant SmartX, SyG 101167328), the Free State of Bavaria under the Excellence Strategy of the Federal Government and the Länder, the Centre for Advanced Laser Applications (CALA), and the Institute of Advanced Study, Technical University of Munich. 
We thank Thomas Koehler (Philips GmbH Innovative Technologies, Hamburg, Germany) for kind assistance during the research.
\subsubsection{\discintname}
The authors have no competing interests to declare that are relevant to the content of this work. 
\end{credits}

\bibliographystyle{splncs04}
\bibliography{refs}

\end{document}